# MagLM: A Domain-Adapted Large Language Model Framework for Magnetic-Property Prediction and Inverse Design

Aditya Chopra,[1] Nikolai Silkin,[1] Ajay Kumar,[1] Yaroslav Mudryk,[1] Anis Biswas,[1] and Prashant Singh[1,2,*]

*[1]Ames National Laboratory, U.S. Department of Energy, Ames, IA 50011, USA*

*[2]Department of Mechanical Engineering, Iowa State University, Ames, IA 50011, USA*

**Abstract:** Predictive design of magnetic materials requires models that connect composition and crystal structure to magnetic performance while accounting for the variability of experimental data. We present MagLM, a domain-adapted framework built on the open-weight large language model, for magnetic-property prediction and inverse design. Four open-weight LLM configurations were evaluated on 22,597 observation–property records, with test partitions grouped by composition and measurement source. On test records yielding valid predictions from both models, multitask fine-tuning reduced mean absolute error (MAE) by 63.6-95.4% relative to the pretrained model. MAEs were 83.15 K for Curie temperature ($R^2 = 0.729$), 22.13 $A·m^2/kg$ for mass-specific saturation magnetization ($R^2 = 0.584$), and 47.75 $kJ/m^3$ for maximum energy product ($R^2 = 0.570$). Structural conditioning produced no statistically resolved improvement over composition-only specialists, whereas multitask learning lowered the maximum-energy-product MAE by 20 $kJ/m^3$ relative to the structure-enriched specialist (95% CI: 4.45-35.78 $kJ/m^3$). For synthesized $Er_{2-x}Yb_xIn$ (x = 0, 0.5, 1.0), predicted Curie temperatures were 54, 18, and 1.7 K, compared with measured values of 47, 16, and 4 K, reproducing the suppression of magnetic ordering with Yb substitution. In inverse design targeting a Curie temperature of 600 K, all evaluated formulas were valid, and 139 of 140 draws satisfied the requested crystal system. MagLM thus provides a framework for quantitative property inference and constrained candidate generation, although phase stability and target-property attainment of generated candidates require independent validation.

***Correspondence:** psingh84@ameslab.gov/prashant40179@gmail.com

## 1. Introduction

Magnetic materials are integral to modern technologies, with applications ranging from electric motors, wind-turbine generators, and energy conversion systems to magnetic refrigeration, sensors, computer hard drives, and advanced memory devices [1,2]. These applications demand distinct combinations of magnetization, anisotropy, coercivity, ordering temperature and magnetocaloric response. Permanent magnets require high remanence and coercivity at operating temperatures, whereas magnetic refrigeration exploits field-induced magnetic entropy changes. Their design therefore requires linking composition, crystal structure and microstructure to magnetic interactions while balancing performance, manufacturability and critical-element demand. Rare-earth-transition-metal magnets combine high magnetization with strong magnetocrystalline anisotropy to sustain magnetic performance and resist demagnetization [1,3]. Reducing rare-earth dependence requires alternatives that preserve these functions through coordinated control of composition, crystal structure, phase stability and microstructure. Understanding how these factors govern magnetic interactions is therefore central to designing materials with targeted performance.

Establishing such predictive relationships is inherently challenging because magnetic properties emerge from complex interactions across electronic, atomic, and microstructural length scales. Exchange interactions govern magnetic ordering, spin-orbit coupling and chemical order influence magnetocrystalline anisotropy, and defects, interfaces, and crystallographic texture play crucial roles in magnetization reversal [3-5]. The Curie temperature ($T_{\mathrm{C}}$) sets the upper temperature limit for spontaneous ferromagnetic order, while saturation magnetization ($\mathrm{M_S}$), coercivity ($\mathrm{H_C}$) and maximum energy product, $\mathrm{(BH)_{max}}$, characterize complementary aspects of magnetic performance. Their relationships are constrained by distinct physical mechanisms, where high $\mathrm{T_C}$ alone does not ensure adequate coercivity at operating temperature, and high $\mathrm{M_S}$ does not guarantee a large $\mathrm{(BH)_{max}}$, which depends on remanence and the shape of the second-quadrant demagnetization curve [6]. Grain refinement and intergranular magnetism further alter coercivity without requiring a new nominal composition [3,5]. Predictive design must therefore connect composition and crystal structure to magnetic interactions while accounting for processing, microstructure and measurement conditions, enabling joint assessment of thermal robustness and usable magnetic performance.

Machine learning (ML) makes parts of this search computationally tractable. Composition descriptors and boosted trees enable rapid screening [7,8], crystal graphs represent atomic connectivity [9], and physics-informed composition models have guided magnetic-materials exploration [10]. Novamag already connects magnetic-property data with computational screening [11], while NEMAD aggregates literature-derived magnetic records [12]. These resources establish a foundation for discovery, but repeated formulas can represent different polymorphs, chemical-ordering states or processing histories. Learning from such evidence requires explicit quantity definitions, provenance and evaluation partitions that prevent related observations from appearing in both training and test sets.

Large language models (LLMs) offer a common sequence representation for formulas, structural metadata and scientific text. GPT-3 established task conditioning through textual instructions and examples [13], while materials-language embeddings and task-specific GPT fine-tuning demonstrated transferable chemical information and quantitative prediction [14,15]. Low-rank adaptation and quantized training reduce the trainable parameter and memory requirements of domain specialization [16,17]; instruction tuning specifies the requested mapping [18]. AtomGPT, text-based inorganic generation and autoregressive crystal models extend this formulation to forward and inverse materials design [19-21], and SuperConGPT applies it to superconductors [22]. Nevertheless, token-generation likelihood does not directly optimize error in physical units, and a plausible-sounding chemical formula does not prove a magnetic material is actually stable. The integration challenge is to connect provenance-aware magnetic records, validated numerical models and constrained generation within an auditable interface. Retrieval and tool-using chemical agents provide relevant precedents [23-26], but magnetic applications additionally require explicit treatment of phase identity, magnetic normalization and processing-dependent targets.

Here we develop MagLM, a QLoRA-adapted fine-tuned open-weight LLM (Qwen4-14B) framework for magnetic-property prediction and conditional materials generation (**Fig. 1**). We freeze the pretrained Qwen3-14B weights in 4-bit NormalFloat format and train rank-16 adapters with a scaling parameter of 16 using loss on the answer tokens. The unified dataset contains 22,597 observation-property records. We compare composition-only and structure-enriched specialists with a shared multitask model for $T_C$, $M_s$ and $(BH)_{max}$. Structural descriptors supply possible composition-matched context, and the measured phase remains unverified. We group observations by composition and recorded measurement source before splitting, and report regression error separately from numerical validity. The inverse models generate a composition from a target $T_C$, or a composition and space group under a supplied crystal-system constraint. Furthermore, measurements on the rare-earth intermetallic series $Er_{2-x}Yb_xIn$ validate the model’s ability to capture composition-dependent magnetic-ordering temperatures, with predictions closely matching experimental values. For inverse-generated candidates, we assess formula validity, symmetry consistency, training-set novelty and agreement with available experimental $T_C$ values.

## 2. Materials and methods

### 2.1. Automated database compilation using LLMs

The literature-derived foundation is NEMAD [12], whose published extraction workflow extends GPTArticleExtractor [27]. In that upstream workflow, XML articles are parsed as text and tables, standard PDFs are converted to structured text, and scanned documents and handbooks are processed using optical character recognition. GPT-*4o* then extracts chemical, structural and magnetic fields into structured records. These extraction procedures belong to the published NEMAD resource; the present work constructs task-specific MagLM corpora through normalization, provenance reconciliation and partitioning of the available observations. A separate extraction-accuracy benchmark is not inferred from downstream prediction scores.

Canonical identities use exact-rational elemental ratios to match reordered or scaled formulas while preserving source spelling. Records retain physical quantity, unit, available measurement context and qualified source links; independently reported measurements need not collapse into one row. $T_C$ is expressed in kelvin, native sample-mass magnetization in $A·m^2\ kg^{-1}$, and $(BH)_{max}$ in $kJ\ m^{-3}$. One emu $g^{-1}$ equals one $A·m^2\ kg^{-1}$ under the same mass definition; volume-specific and per-entity magnetizations remain separate. Archived normalized targets are retained for benchmark reproducibility rather than retrospectively rescaled. Structural evidence is represented separately from property provenance, where a composition-matched structure or structural citation alone does not identify the specimen used for a magnetic measurement. Curie, Néel, blocking, compensation and Curie-Weiss temperatures must likewise remain physically distinct in subsequent curation.

## 2.2. Fine-tuning large language models

We used Qwen3-14B [28] with QLoRA [17]. In a separate backbone check, numeric-format compliance before task fine-tuning was 82.7% for Qwen3-8B and 100% for Qwen3-14B. Both reached 100% after fine-tuning. The fine-tuned LLMs published tool-calling results for the original models also informed backbone selection [28]. Training kept the backbone frozen in 4-bit NormalFloat with double-quantized scales, BF16 computation and FP32 trainable adapters. For a projection $W_0$, LoRA gives $W = W_0 + (\alpha/r)BA$ [16]. We set rank r and scaling parameter $\alpha$ to 16. The adapters targeted the attention query, key, value and output projections and the feed-forward gate, up and down projections, for 64,225,280 trainable parameters. The forward recipe used AdamW with learning rate $3 \times 10^{-4}$, $\beta_1 = 0.9$, $\beta_2 = 0.999$, $\varepsilon = 10^{-8}$, weight decay 0.01, gradient clipping at 1.0 and zero dropout. We trained for four epochs with microbatch size two, four gradient-accumulation steps, linear decay after 3% warmup and seed 42. Completion-only cross-entropy supervised the answer and end-of-turn tokens and masked prompts and padding. The multitask adapter sampled tasks at their natural frequencies in the training data.

The multitask checkpoint minimized the equal-weight mean of the three primary validation MAEs after dividing each by its train-only median-baseline MAE. The selected checkpoint was epoch 4 at update 9,040. Specialists selected the minimum eligible validation MAE for their property, using all $T_C$ and $(BH)_{max}$ validation observations and the native mass-specific subset for $M_s$. Exact selection ties favored the earlier epoch. The selected forward specialists were at epoch 4, after 6,232 updates for $T_C$, 2,524 for $M_s$ and 288 for $(BH)_{max}$. Forward inference used the unquantized BF16 backbone with FP32 adapters and greedy decoding in non-thinking mode, selecting the highest-probability token at each step without generating an explicit reasoning trace. The parser accepted one finite scalar, with a budget of 16 tokens for $T_C$ and $M_s$ and 32 for $(BH)_{max}$. The inverse adapters selected epoch 2 by validation completion loss and sampled at temperature 0.8 and top-p 0.95, with top-k disabled, a 128-token budget and deterministic per-draw seeds beginning at 42.

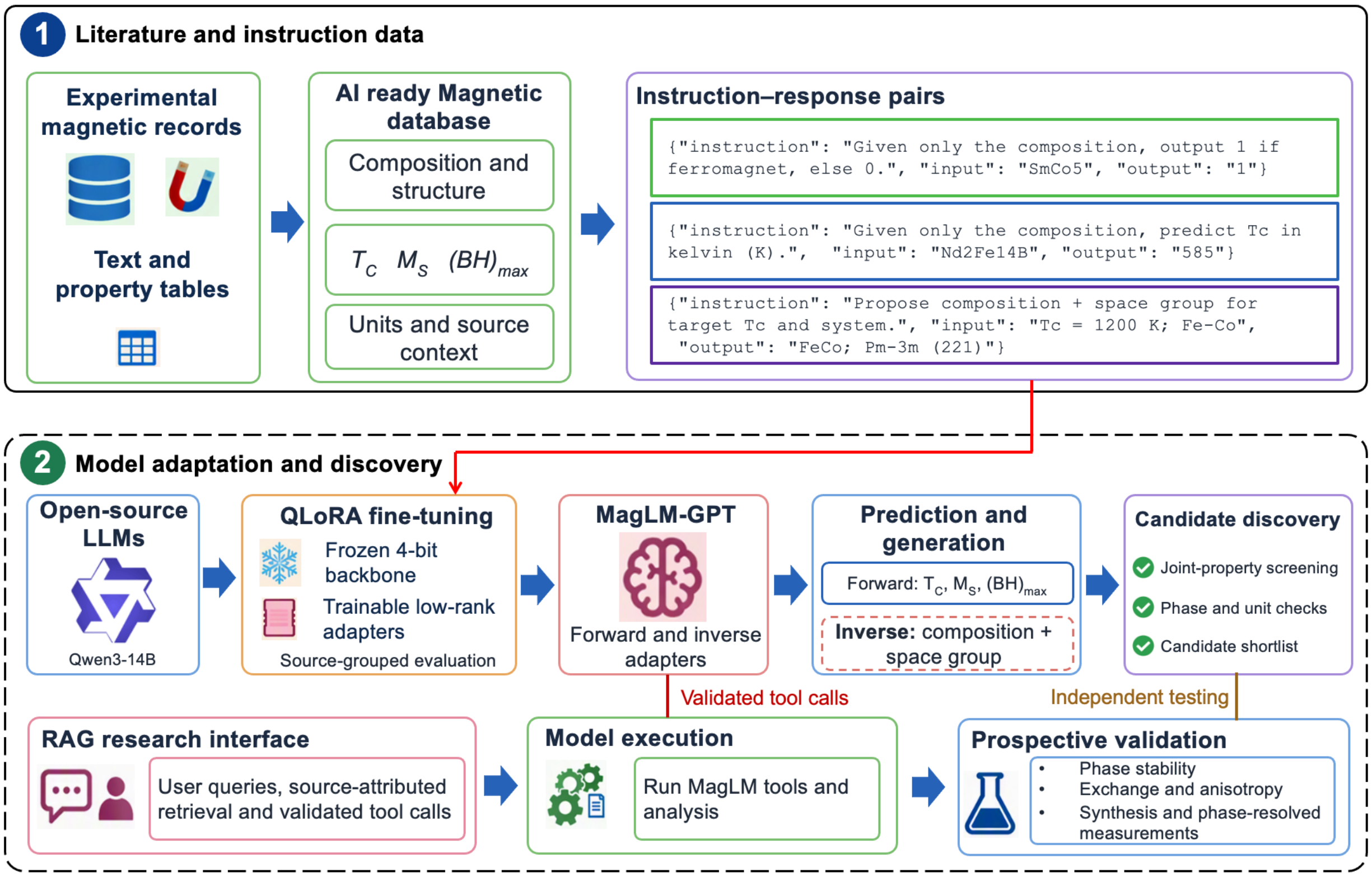

***Figure 1.*** *MagLM-GPT workflow for magnetic-materials discovery. Experimental records are converted into instruction datasets for QLoRA fine-tuning of Qwen3-14B. The resulting forward model predicts $T_C$, $M_S$, and $(BH)_{max}$, while inverse model generates candidate compositions and space groups. A retrieval-augmented interface supports model execution and candidate screening, followed by prospective computational and experimental validation.*

## 2.3. Dataset preparation and instruction templates

Canonical composition and recorded measurement-source links formed connected components across tasks. We assigned each whole component to single fold, resulting in an exact 80/10/10 split of 18,077 training, 2,260 validation and 2,260 test records across 9,440 active components. The specialists and the multitask model use the same fold assignments for their respective observations. We evaluated pretrained Q-LLM on the primary test cohorts using the multitask prompts. The split controls documented dependencies while unrecorded source lineage and pretrained-model exposure remain possible.

Forward instructions specify the property, chemical formula and output unit and request one numerical completion. Composition-only prompts retain the task, unit and applicable measurement context. Structure-enriched prompts can include lattice lengths and angles, bond-length and coordination statistics, space group, crystal system and reported structure type. When several candidates match a composition, the prompt preserves the alternatives and their missing fields. These summaries provide composition-matched evidence for possible structures. The multitask model shares one adapter across property-conditioned requests. Each request asks for one property. Temperature completions use 0.001 K serialization, while evaluation uses the original exact references.

Inverse Model A maps target $T_C$ to a formula using 12,457/1,558/1,558 training/validation/test identities after removing four zero-valued training targets. Model B maps target $T_C$ and crystal system to a formula followed by “| SG” and an integer, using 3,631/135/149 identities with eligible same-report system/group labels. This defines $p\ (c, g \mid T^*, s)$, rather than a unique inverse of the forward relation. Evaluation used ten draws at each of eight temperatures (100, 200, 300, 500, 700, 900, 1,000 and 1,200 K), with B constrained to cubic symmetry, followed by a 600 K sweep with 140 draws per fit and 20 draws per crystal system for B. Recognized elements, positive stoichiometries, output grammar and space-group range were checked separately. Canonical composition determines novelty relative to a stated training set or catalogue; available experimental-reference medians determine target recovery. Subsequent forward screening uses frozen adapters but retains shared-corpus ancestry as a statistical dependence.

## 2.4. Feature-based machine learning models

The composition XGBoost baseline used a train-only elemental-fraction vocabulary plus 23 descriptors. MAGPIE XGBoost used 132 descriptors with train-only preprocessing and correlation pruning at 0.95 [7,8]. Composition models used 700 trees, depth five, learning rate 0.05 and L2 penalty one for $T_C$ or ten for $M_s$ and $(BH)_{max}$. MAGPIE models used 500 trees, depth six, learning rate 0.05 and L2 penalty one. Each property also had a train-median baseline. Primary comparisons use the same observations, exact reference values and units within each property.

Evaluation reports mean absolute error (MAE), root mean squared error (RMSE), the coefficient of determination ($R^2$) and numerical validity. We include invalid responses in the coverage denominator and compute regression metrics over valid outputs. The direct comparison with pretrained Qwen3-14B uses common valid rows. Paired MAE differences use 10,000 bootstrap resamples of whole frozen source components with seed 42. Resampling carries all matched observations in each drawn component and preserves their weights. The resulting 95% intervals describe the fitted models and their documented source grouping. Retraining variability is outside their scope. Each physical quantity is scored in its own unit.

## 2.5. Sample preparation and crystal structure

To experimentally validate the predictive capability of the model, we selected a series of rare-earth intermetallic compounds, $Er_{2-x}Yb_xIn$. In general, the $R_2In$ (R = rare earth) family is known to exhibit a rich variety of magnetic phases, competing magnetic interactions, diverse magnetic ground states, and unconventional magnetic phase transitions, along with distinct crystal structures [29]. The incorporation of two different rare-earth elements introduces additional complexity through the interplay of compositional, structural, and magnetic degrees of freedom. In particular, the two end-member compounds, $Er_2In$ and $Yb_2In$, exhibit distinct crystal structures (hexagonal and orthorhombic, respectively) and contrasting magnetic ground states (ferromagnetic and diamagnetic, respectively). The $Er_{2-x}Yb_xIn$ series thus provides a versatile platform for investigating the evolution of magnetic ordering with progressive Yb substitution and exploring the influence of compositional variations, structural effects, and modified interatomic exchange interactions. These characteristics make this system particularly suitable for validating the model's ability to capture composition-dependent magnetic behavior and reliably predict magnetic transition temperatures in complex intermetallic systems.

Polycrystalline samples with nominal compositions $Er_2In$ ($x = 0$), $Er_{1.5}Yb_{0.5}In$ ($x = 0.5$), and ErYbIn ($x = 1.0$) were synthesized using high-purity elemental Er, Yb, and In in stoichiometric proportions. The parent compound, $Er_2In$, was prepared by conventional arc melting on a water-cooled copper hearth under a purified argon atmosphere. The Yb-containing samples were synthesized in tantalum crucibles sealed under a partial helium atmosphere. The crucibles were heated in an induction furnace under vacuum at 1600 °C for one hour and subsequently cooled to room temperature. To promote compositional homogeneity, the crucibles were inverted and subjected to a second heating cycle under identical conditions. The crucibles were then sealed in quartz ampoules under an argon atmosphere and annealed at 950 °C for seven days, followed by furnace cooling.

Room-temperature powder X-ray diffraction measurements were performed to characterize the crystal structure of the synthesized samples. Rietveld refinement of the diffraction patterns using the FullProf software package showed that all three compositions predominantly crystallize in the hexagonal $Ni_2In$-type structure with the space group $P6_3/mmc$. Both lattice parameters and the unit-cell volume increase systematically with Yb concentration. Retention of the same primary structure allows the composition dependence of magnetic ordering to be examined without a change in average crystallographic symmetry.

## 3. Results and discussion

### 3.1. Construction of the experimental magnet database

MagLM contains 22,597 observation–property records, comprising 15,577 $T_C$, 6,307 $M_S$ and 713 $(BH)_{max}$ observations (**Table 1**). The unified release draws on the NEMAD compilation [12] and curated energy-product measurement records. During source reconciliation, independently reported measurements are preserved, while records with known dependencies are grouped into the same data fold to prevent data leakage. Notably, the largest connected component spans 5,147 training observations, demonstrating why simple row-wise splitting would underestimate inter-sample dependence. On the unified test split, 540 $T_C$, 548 $M_S$ and 38 $(BH)_{max}$ observations have some structural information. Qualified geometry is available for 316, 119 and five observations, respectively. For $M_S$, structural-coverage counts span all 631 test observations, where the primary cohort consists of 329 native mass-specific measurements, while the remaining 302 records are categorized by quantity, unit, and normalization. Across the dataset, composition-matched descriptors provide structural context, though specific phase assignments remain unverified for the measured specimens.

***Table 1.** Unified experimental populations. Native mass-specific $M_s$ is included in the all-representations count.*

| Experiment or task | Train | Validation | Test | Total |
| --- | --- | --- | --- | --- |
| Unified $T_C$ | 12,461 | 1,558 | 1,558 | 15,577 |
| Unified $M_S$ all representations | 5,045 | 631 | 631 | 6,307 |
| Unified native mass-specific $M_S$ | 3,251 | 329 | 329 | 3,909 |
| Unified $(BH)_{max}$ | 571 | 71 | 71 | 713 |
| Unified all tasks | 18,077 | 2,260 | 2,260 | 22,597 |

## 3.2. Magnetic-property prediction on the unified test split

In **Figure 2** and **Table 2**, we compare four fine-tuned LLM configurations on the unified test split. All three fine-tuned configurations substantially reduced MAE relative to the pretrained backbone across the three properties. On common valid outputs, multitask fine-tuning reduced MAE from 337.85 to 83.17 K for $T_C$, from 60.83 to 22.13 $A·m^2/kg$ for native mass-specific $M_S$, and from 1,045.63 to 47.75 $kJ/m^3$ for $(BH)_{max}$. These improvements demonstrate the benefit of domain adaptation on the evaluated split, although the exceptionally large pretrained error for $(BH)_{max}$ amplifies the apparent gain. XGBoost results in Supplementary **Table S1** and **Figure S7** provide an important reference for assessing performance against conventional regression. Prediction coverage and evaluation cohorts also require distinction. The pretrained open-weight LLM returned finite predictions for 1,957 of 1,958 primary requests, with one missing $T_C$ prediction. Including that additional observation in the multitask evaluation gives the $T_C$ MAE of 83.15 K reported in **Table 2**, compared with 83.17 K on the common valid cohort. The multitask adapter returned valid numerical predictions for all 2,260 test requests, including auxiliary $M_S$ quantities. This complete numerical coverage supports consistent evaluation, while physical plausibility and predictive accuracy require separate assessment.

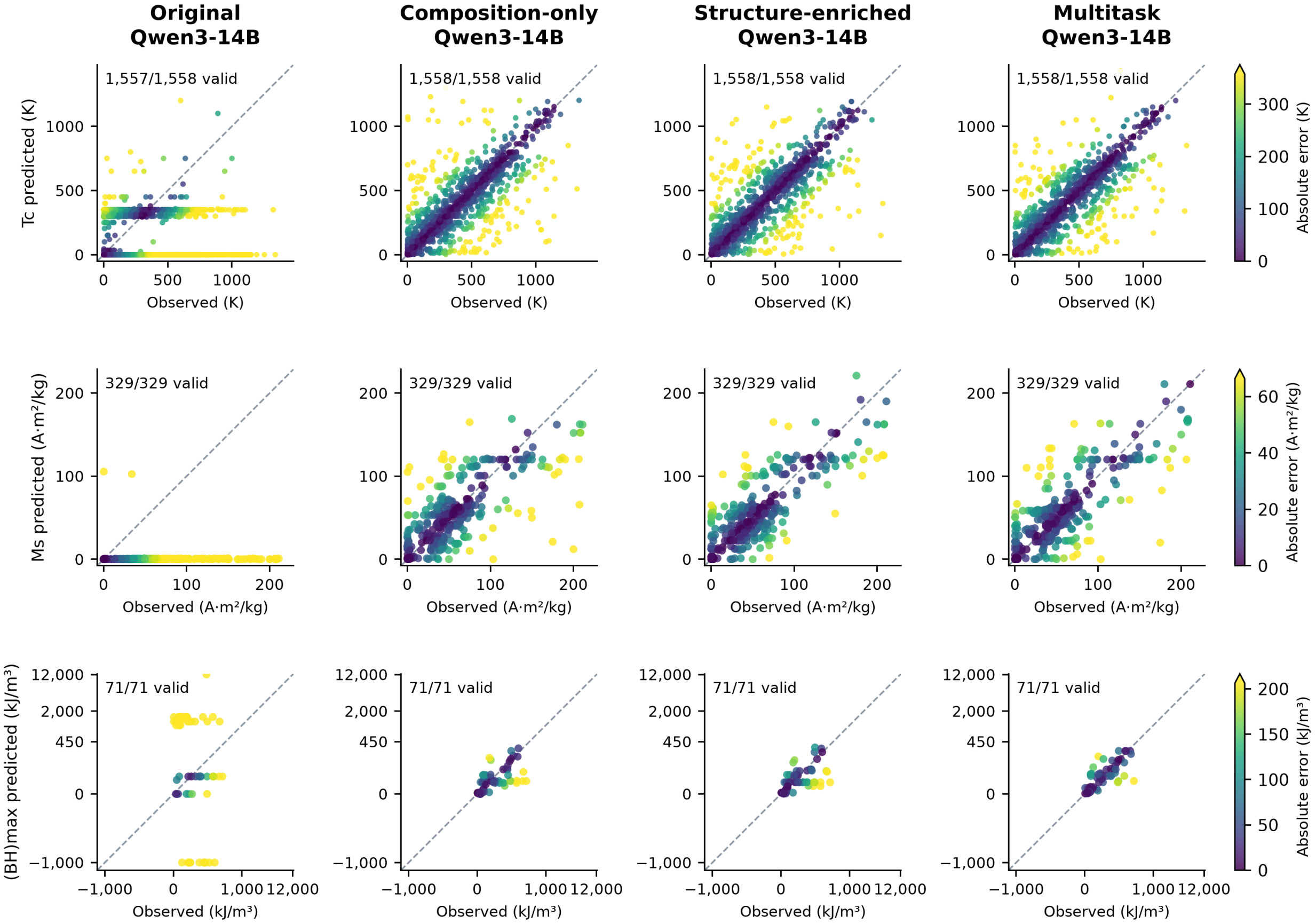

***Figure 2.*** *Predicted versus measured values on the unified holdout. Rows show $T_C$, native mass-specific $M_s$ and $(BH)_{max}$. Columns show pretrained Qwen3-14B, composition-only, structure-enriched, and multitask models. Panel labels give valid outputs and cohort totals. Dashed lines mark parity. Each row shares its axis limits and absolute-error scale, which saturates at the 95th percentile across the fitted LLM variants. The $(BH)_{max}$ row uses symmetric logarithmic axes to retain extreme pretrained predictions.*

The evidence for an additional benefit from structural enrichment is considerably weaker. Composition-only fine-tuning yielded MAEs of 88.72 K for $T_C$, 24.35 $A·m^2/kg$ for native mass-specific $M_S$, and 67.69 $kJ/m^3$ for $(BH)_{max}$. Adding structural context changed these values to 86.12 K, 22.12 $A·m^2/kg$ and 67.75 $kJ/m^3$, respectively. Thus, the point estimates suggest modest improvements for $T_C$ and $M_S$ and essentially unchanged performance for $(BH)_{max}$. However, paired uncertainty estimates do not resolve the direction of these effects. The MAE differences, defined as structure-enriched minus composition-only, were -2.60 K for $T_C$ (95% CI: -8.66 to +3.12 K), -2.23 $A·m^2/kg$ for native mass-specific $M_S$ (-4.91 to +0.31 $A·m^2/kg$), and +0.05 $kJ/m^3$ for $(BH)_{max}$ (-9.46 to +11.61 $kJ/m^3$). All intervals included zero. Restricting $T_C$ evaluation to records with qualified geometry (N = 316) likewise produced an inconclusive difference of +3.44 K (-9.74 to +16.82 K). Interpretation is further limited by the structural inputs, which describe composition-matched candidate structures whose correspondence to the measured specimen phases remains unresolved. Consequently, these results leave the predictive value of reliable, phase-resolved structural information open.

***Table 2.*** *Held-out performance of the four fine-tuned open-weight LLM configurations on the unified split. N is the eligible cohort size. Valid counts finite numerical outputs. MAE and RMSE use the stated units.*

| Property (unit) | Model | N | Valid | MAE | RMSE | $R^2$ |
|---|---|---:|---:|---:|---:|---:|
| **$T_C$ (K)** | Original pretrained | 1,558 | 1,557 | 337.85 | 425.44 | -1.187 |
| | Composition-only | 1,558 | 1,558 | 88.72 | 167.05 | 0.663 |
| | Structure-enriched | 1,558 | 1,558 | 86.12 | 157.63 | 0.700 |
| | Multitask | 1,558 | 1,558 | 83.15 | 149.65 | 0.729 |
| **$M_S$ ($A·m^2/kg$)** | Original pretrained | 329 | 329 | 60.83 | 77.54 | -1.585 |
| | Composition-only | 329 | 329 | 24.35 | 35.06 | 0.472 |
| | Structure-enriched | 329 | 329 | 22.12 | 29.77 | 0.619 |
| | Multitask | 329 | 329 | 22.13 | 31.10 | 0.584 |
| **$(BH)_{max}$ ($kJ/m^3$)** | Original pretrained | 71 | 71 | 1,045.63 | 1,725.75 | -227.315 |
| | Composition-only | 71 | 71 | 67.69 | 97.45 | 0.272 |
| | Structure-enriched | 71 | 71 | 67.75 | 97.54 | 0.271 |
| | Multitask | 71 | 71 | 47.75 | 74.90 | 0.570 |

The structure-enriched specialists with multitask model on matched observations are compared in **Figure 3**. For $T_C$, the specialist and multitask MAEs were 86.12 and 83.15 K. The paired difference of +2.98 K (95% CI −2.08 to +8.10 K) leaves the multitask advantage inconclusive. Native mass-specific $M_S$ MAEs were nearly identical at 22.12 and 22.13 $A·m^2/kg$, for a paired difference of -0.01 $A·m^2/kg$ (95% CI −2.38 to +2.38 $A·m^2/kg$). For $(BH)_{max}$, multitask model achieved 47.75 $kJ/m^3$ versus 67.75 $kJ/m^3$ for the specialist. The paired difference of +20.00 $kJ/m^3$ (95% CI +4.45 to +35.78 $kJ/m^3$) was the clearest improvement over the structure-enriched specialists. Twenty-five of the 71 specialist predictions fell within ±1 $kJ/m^3$ of 100, while the corresponding references ranged from 29.50 to 423.07 $kJ/m^3$. The $(BH)_{max}$ test cohort spanned 57 source components and about 33 effective components, limiting inference beyond this cohort. The fitted models differed in update counts, warmup and task mixtures, so the observed differences leave the contribution of multitask knowledge transfer unresolved. Aggregate error also conceals limitations relevant to discovery. Unified $T_C$ bias changes from +33.09 K below 300 K to -150.3 K at or above 900 K, where MAE reaches 175.5 K (SI **Fig. S1**). A high predicted-temperature cutoff can consequently reject genuinely high-temperature materials. The separate experimental comparison below examines substitution response and formula representation, which are not resolved by pooled error.

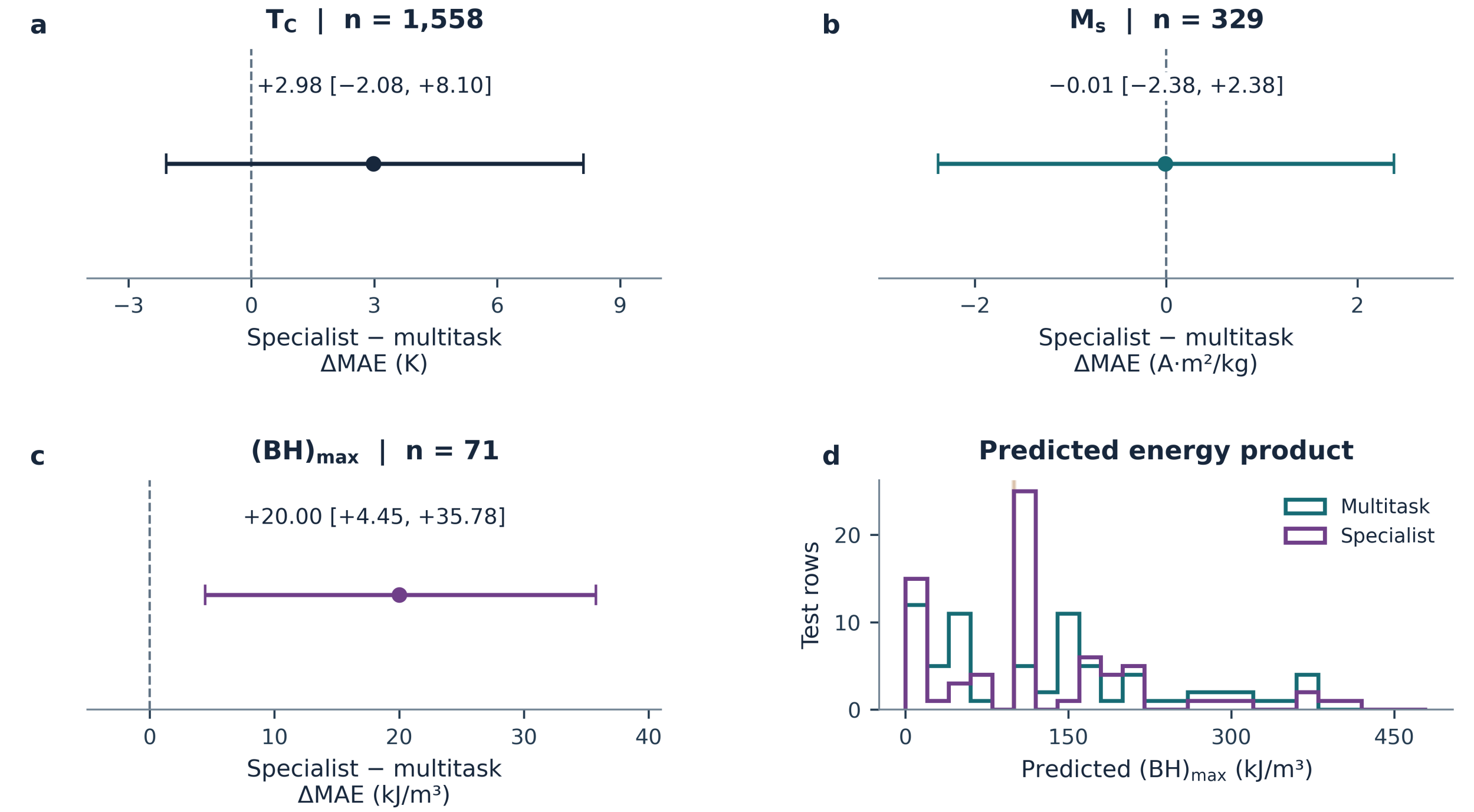

***Figure 3.*** *Structure-enriched specialists versus multitask model on the unified holdout. (a–c) Paired mean absolute error differences (specialist minus multitask) for $T_C$, native mass-specific $M_S$ and $(BH)_{max}$, respectively. Points show the differences and bars show 95% source-component bootstrap intervals. Differences are computed before rounding. Positive values favor multitask model. (d) Distribution of $(BH)_{max}$ predictions for the two models. Shading marks 99–101 $kJ/m^3$, which contains 25 of 71 specialist predictions.*

## 3.3. Curie temperature prediction and comparison with experiments

We compared fine-tuned model and MAGPIE-XGBoost predictions of Curie temperature for 19 experimental observations supplied in a reference worksheet. Published studies provide context for the transitions discussed below. The worksheet does not establish which specimens, if any, were synthesized and measured for this study. Across the 19 records (**Table 3**), fine-tuned model yields MAE = 33.0 K, RMSE = 44.2 K and $R^2 = 0.624$, compared with 32.0 K, 43.0 K and 0.643 for XGBoost. Both models place 16/19 predictions within 50 K of the supplied values. These statistics quantify agreement with the worksheet, whose checkpoint identity, measurement provenance and training overlap are unresolved; they do not establish prospective experimental validation.

The $R_2In$ family provides a chemically controlled probe of systematic change in magnetic properties across the lanthanide series, where fine-tuned LLM correctly predicts $Eu_2In$ at 54 K against 55 K, but places $Tm_2In$ at 105 K against 17 K [29]. Hyperfine measurements show that exchange coupling and anisotropy vary across this family [30], while the isosymmetric first-order transition in $Eu_2In$ demonstrates that a symmetry label alone cannot characterize magnetoelastic behavior [31]. The $Pr_2In$ and $Nd_2In$ studies report distinct transition signatures [32, 33]. For $Sm_7Pd_3$, the 120 K prediction underestimates the experimentally reported $T_C$ = 169 K transition by 49 K [34]. Literature comparison also exposes target-definition uncertainty, where PrNdIn is reported near 86 K rather than the worksheet’s 90 K [35], and zero-field Gd orders at 294 ± 1 K rather than 300 K [36]. While LLM predicted $T_C$ of 291 K for Gd is therefore 3 K below that independent reference. Most consequentially, the worksheet’s 77 K for $DyCo_2$ requires verification against calorimetry locating the magnetic critical endpoint at 138.5 ± 0.5 K and 0.4 ± 0.1 T [37]; pressure-dependent results [38] cannot resolve this discrepancy without specimen and measurement metadata.

***Table 3.*** *Curie-temperature comparison with supplied worksheet values. All temperatures are in K. XGBoost predictions retain worksheet precision. The literature citations provide context for the listed transitions. Specimen-level provenance remains unresolved.*

| Composition | Experimental $T_C$ | Fine-tuned LLM | XGBoost | Experimental literature [29] |
| --- | --- | --- | --- | --- |
| $Pr_2In$ | 57 | 44 | 52.7 | $Pr_2In$ study [32] |
| $Nd_2In$ | 110 | 80 | 69.7 | $Nd_2In$ study [33] |
| $Sm_2In$ | 152 | 200 | 89.2 | $R_2In$ family [30] |
| $Eu_2In$ | 55 | 54 | 102.7 | $Eu_2In$ study [31] |
| $Gd_2In$ | 190 | 220 | 212.5 | $R_2In$ family [30] |
| $Tb_2In$ | 165 | 160 | 138.3 | Family context [33] |
| $Dy_2In$ | 130 | 120 | 118.1 | $R_2In$ family [30] |
| $Ho_2In$ | 85 | 100 | 98.3 | $R_2In$ family [30] |
| $Er_2In$ | 47 | 54 | 36.8 | $R_2In$ family [30] |
| $Tm_2In$ | 17 | 105 | 44.8 | Published 17 K [29] |
| GdNi | 71 | 72 | 98.9 | Co-substitution series [39] |
| $GdNi_{0.95}Co_{0.05}$ | 83 | 72 | 101.1 | Co-substitution series [39] |
| $GdNi_{0.9}Co_{0.1}$ | 102 | 72 | 101.2 | Co-substitution series [39] |
| $GdNi_{0.85}Co_{0.15}$ | 115 | 72 | 105.9 | Co-substitution series [39] |
| GdZn | 269 | 175 | 172.2 | GdZn/Ga study [41] |
| PrNdIn | 90 | 45 | 45.1 | 86 K reported [35] |
| $DyCo_2$ | 140 | 168 | 180.2 | Label unresolved [37, 38] |
| $Sm_7Pd_3$ | 169 | 120 | 127.8 | 169 K reported [34] |
| Gd | 293.7 | 291 | 300 | 294 1 K, zero field [36] |

*The later worksheet block contains repeats, alternate labels and missing measurements and is not pooled: $Er_2In$ is listed at both 40 and 46 K; a separate $GdZn_2$ entry gives 76.5 K with predictions of 72 K (LLM) and 98.17 K (XGBoost), but lacks verified source attribution.*

Local substitution response is more restrictive than agreement at isolated compositions. In $GdNi_{1-x}Co_x$, the reported temperatures rise from 71 to 83, 102 and 115 K at $x = 0$, 0.05, 0.10 and 0.15, consistent with the experimental Co-substitution study [39]. The fine-tuned model remains at 72 K, whereas XGBoost increases only from 98.95 to 105.87 K with endpoint responses of 0 and 6.93 K, respectively, versus 44 K experimentally. The CrB-type crystallography in the Co-poor $GdNi_{1-x}Co_x$ must also be distinguished from the MoB-type structure at higher Co content [40]. Related $GdZn_{1-x}Ga_x$ experiments also show that exchange-driven magnetic temperatures can shift without any change to the crystal’s symmetry [41]. These results identify a missing local composition response; they do not establish its origin in specific attention heads or adapter weights. Moreover, the equivalent strings GdNi, $Gd_{20}Ni_{20}$ and $Gd_{50}Ni_{50}$ give slightly different estimates of 72, 75 and 70 K, while XGBoost remains at 98.95 K. Autoregressive supervision does not impose stoichiometric invariance, motivating canonicalized inputs and evaluation of substitution trends alongside MAE and $R^2$. We also evaluated a separate five-entry Sn-doped Mn-Fe-Ni-Si series with reference transition temperatures spanning 207-316 K. For physical context, Eggert et al. investigated a closely related Al-substituted series (Fe-doped $MnNiSi_{0.95}Al_{0.05}$), demonstrating how controlled transition-metal substitution tunes coupled magnetostructural transitions near room temperature [42].

## 3.4. Experimental validation of MagLM Curie-temperature predictions

The temperature dependence of dc magnetic susceptibility ($\chi$), measured under an applied field of 100 Oe for the three $Er_{2-x}Yb_xIn$ compounds, is shown in **Fig. 4a**. The parent compound, $Er_2In$, shows a clear onset of ferromagnetic transition at 47 K in consistent with previous studies [30]. Increasing Yb content shifts the transition to lower temperatures. Curie temperatures were determined from the first derivative of susceptibility with respect to temperature ($d\chi/dT$), shown in the inset of **Fig. 4a**. The minima in $d\chi/dT$ define the transition temperatures used for comparison with the model predictions.

As shown in **Fig. 4b** the Curie temperatures predicted by MagLM shows good agreement with the experimentally determined values across the $Er_{2-x}Yb_xIn$ series. The experimental Curie temperature progressively decreases from approximately 47 K for $Er_2In$ ($x = 0$) to 16 K for $Er_{1.5}Yb_{0.5}In$ ($x = 0.5$) and 4 K for ErYbIn ($x = 1.0$), compared with the corresponding MagLM predictions of 54, 18, and 1.7 K, respectively. The observed suppression of ferromagnetic ordering is consistent with the dilution of the magnetic $Er^{3+}$ sublattice by nominally nonmagnetic $Yb^{2+}$ ions and the modification of effective exchange interactions accompanying lattice expansion. MagLM successfully captures this composition-dependent evolution of the Curie temperature demonstrating its predictive capability in chemically substituted rare-earth intermetallic systems.

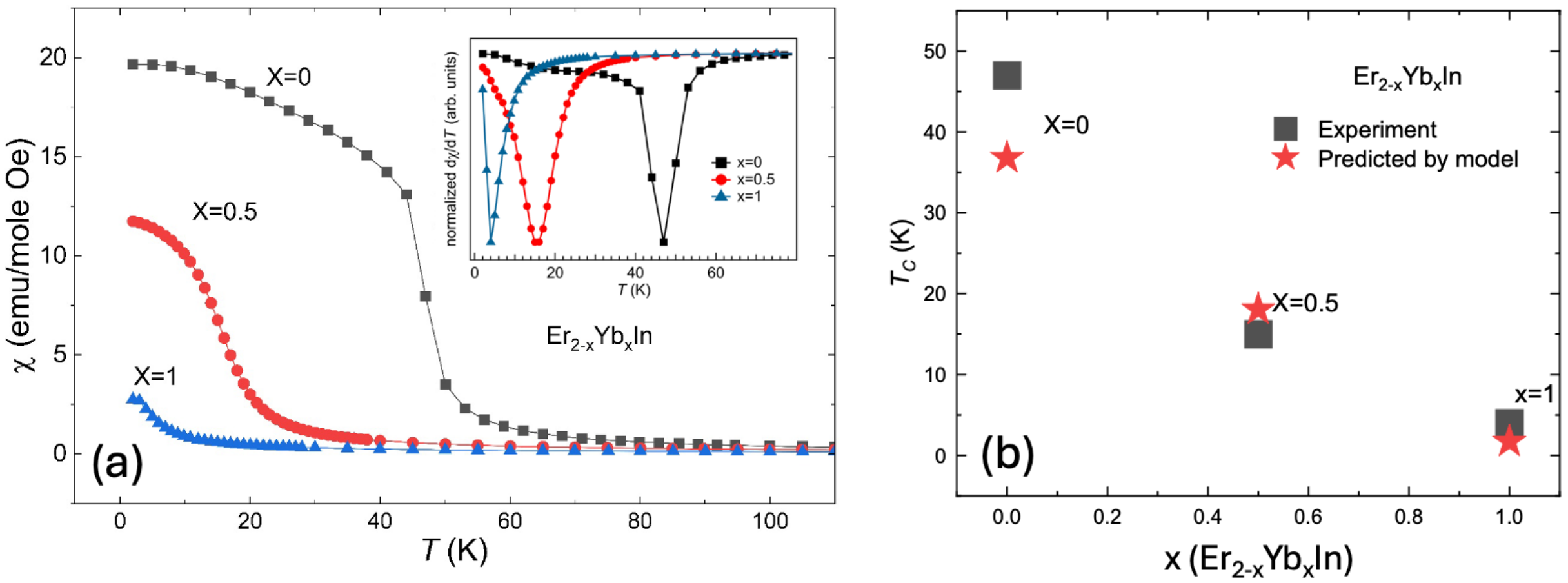

***Figure 4.*** *(a) Temperature dependence of dc magnetic susceptibility ($\chi$) of $Er_{2-x}Yb_xIn$ measured at 100 Oe. The inset shows the temperature derivative ($d\chi/dT$). Minima in $d\chi/dT$ define the Curie temperatures ($T_C$). (b) Experimental and model-predicted Curie temperatures of $Er_{2-x}Yb_xIn$.*

## 3.5. Inverse design of new magnets using fine-tuned LLMs

Inverse design conditions the autoregressive decoder on a target Curie temperature and generates a composition (Model A), or a composition and space group under an additional crystal-system constraint (Model B). Separate QLoRA adapters were trained on 12,457 and 3,631 observations, respectively, and selected at epoch 2 by within-task validation completion loss (SI **Section S3**). Across eight target temperatures, fine-tuning raises strict validity from 14/80 to 80/80 for A and from 2/80 to 80/80 for B, yielding 78 and 71 distinct compositions (SI **Table S3**). Much of the baseline rejection arises from Unicode or LaTeX notation, where this improvement establishes machine-readable output control, not chemical stability. Model B generates cubic space-group numbers in all 80 draws, with 24/26 eligible draws matching a source-reported composition–symmetry pair.

In the separate 600 K sweep, Model B satisfies the requested crystal system in 139/140 draws; the exception assigns tetragonal group 140 to a triclinic request (**Fig. 5**). Models A and B generate 137 and 133 distinct formulas, of which 110 and 114 are absent from the larger A training population (**Table 4**). Only 19 and 15 have experimental references, and each model recovers three compositions within 50 K of the target; all six occur in the A training set. The corresponding median deviations, 107.5 and 181.0 K, describe different covered subsets. On the eight-temperature experiment, a training-only nearest-temperature retrieval baseline achieves reference MAEs of 3.71 and 30.91 K on 53 and 72 covered draws, compared with 154.53 and 250.12 K on 21 and 27 covered generative draws (SI **Table S12**). These unequal populations preclude a controlled accuracy ranking, but they show that generation has not established an advantage over retrieval for recovering known target temperatures. Its distinct contribution is proposing compositions beyond the indexed training examples.

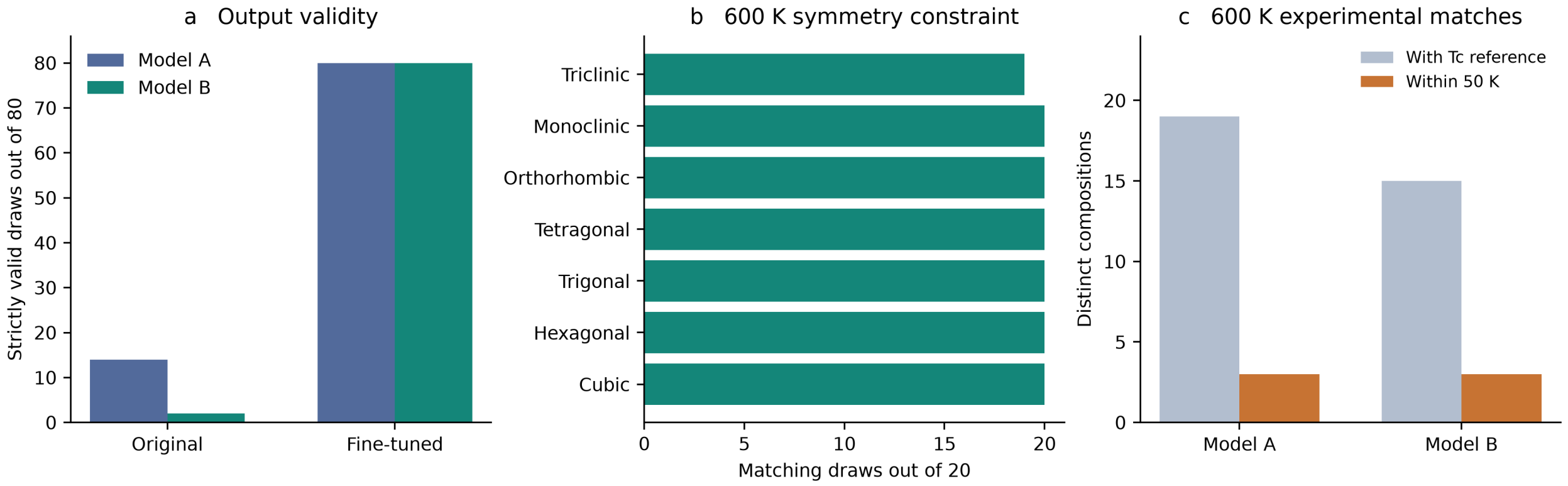

***Figure 5.*** *Inverse generation and experimental-reference recovery. (a) Strict formula validity before and after fine-tuning over 80 draws per fit. (b) Model B crystal-system agreement in the 600 K sweep. (c) Unique formulas with experimental references and those whose reference median is within 50 K of the target. Covered subsets differ between fits; the figure does not measure experimental discovery yield.*

The broader archived forward screens place 54/228 compositions novel to their originating inverse fit within ±50 K of 600 K with the composition predictor, and 78/268 screened formulas within this interval with the multitask predictor; each includes ten exact 600 K estimates. These are separate populations from the supplied 140-row Model B table. Shared corpus ancestry makes forward agreement a prioritization signal rather than independent validation. Physically, the localized-spin Hamiltonian $H = -\sum_{i<j} J_{ij} e_i . e_j$ relates ordering to exchange strengths and connectivity, not to a space-group label alone. Candidate-specific exchange calculations and finite-temperature spin simulations are therefore required to assess the proposed $T_C$ [43,44]; phase stability, anisotropy and reversal behavior impose additional constraints on permanent-magnet performance. Phase-dependent MnCoGe and FeGe benchmarks illustrate this distinction (SI **Section S3.5**) [45,46].

***Table 4.*** *The 600 K inverse-generation sweep. Novelty uses the larger A training population as a common reference. Reference coverage and within-50-K counts are unique formulas; median deviation uses only covered formulas.*

| Fit | Valid / draws | Unique | Novel to A train | Tc covered | Within 50 K | Median \|ΔTc\| |
| --- | --- | --- | --- | --- | --- | --- |
| A | 140/140 | 137 | 110 | 19 | 3 | 107.5 K |
| B | 140/140 | 133 | 114 | 15 | 3 | 181.0 K |

## 3.6. Prioritization of magnetic candidates and comparison with established materials

The supplied Model B table contains 140 draws and 133 distinct canonical compositions; 34/133 have predicted $T_C$ = 550-650 K, including six at exactly 600 K. For high-temperature magnet prioritization, we additionally apply the post hoc joint thresholds $T_C \geq 550$ K, $M_S \geq 100$ $A \cdot m^2\ kg^{-1}$ and $(BH)_{max} \geq 100$ $kJ\ m^{-3}$, which retain ten compositions (SI **Table S15**). This screen favors predicted performance above a minimum temperature rather than fidelity to the 600 K request. **Table 5** selects chemically interpretable 1:12 candidates, a nominal alloy proposal, a lower-temperature secondary candidate and a known high-$T_C$ control. Exact-composition novelty and training absence are unverified because the sheet provides neither candidate-level training membership nor external-database identifiers.

The 1:12 family provides the clearest physical basis for follow-up. $SmFe_{10.5}V_{1.5}$ is an established reference, where predicted 100.3 $kJ\ m^{-3}$ exceeds the 40-50 $kJ\ m^{-3}$ reported for melt-spun and crystallized material [47], emphasizing the missing processing dependence. $DyFe_{10.5}Ti_{1.5}N$ retains a rare-earth:(Fe + Ti) ratio of 1:12 and is a plausible interstitial-nitride hypothesis, rather than a verified 800 K magnet. Calculations for $NdFe_{11}TiN$ show that interstitial nitrogen changes both Fe-derived magnetization and the Nd crystal field governing axial anisotropy [48]. Related, chemically distinct $(Nd,Zr)(Fe,Co)_{11.5}Ti_{0.5}N_{\alpha}$ magnets exhibit $T_C$ above 840 K and saturation polarization of 1.67 T [49], while Nd–Fe–Mo nitride ribbons reach approximately 623 K with polarization of 1.15 T and coercivity of 0.6 T [50]. These benchmarks support the family’s potential, not the numerical predictions for the generated formulas. In particular, neutron diffraction on $DyFe_{11}Ti$ establishes antiparallel Dy-Fe coupling and spin reorientation within an unchanged $ThMn_{12}$ lattice [51]; replacing Nd by Dy or Er can therefore alter net magnetization and easy-axis direction without changing space group.

***Table 5.*** *Literature-guided shortlist from the Model B 600 K sweep. All numerical predictions are from the supplied multitask sheet; literature values are identified separately. SG is the generated space-group label. $M_S$ is in $A·m^2\ kg^{-1}$; $(BH)_{max}$ is in $kJ\ m^{-3}$.*

| Composition | Generated SG | $T_C$ | $M_S$ | $(BH)_{max}$ | Evidence and priority |
|---|---|---|---|---|---|
| $SmFe_{10.5}V_{1.5}$ | *I4/mmm (139)* | 600 | 120 | 100.3 | Known benchmark; measured $(BH)_{max}$ = 40–50 for processed alloys [47]. |
| $DyFe_{10.5}Ti_{1.5}N$ | *I4/mmm (139)* | 800 | 120 | 102.7 | Priority nitride hypothesis; 1:12 host plausible. N occupancy, stability and ferrimagnetism require testing [48,51]. |
| $PrFe_{10}Co_2$ | *I4/mmm (139)* | 660 | 135 | 152.8 | High predicted joint performance; lacks Ti/V/Mo stabilizer. Phase stability and axial anisotropy unresolved [49]. |
| $Nd_{0.8}Er_{0.2}Fe_{11}Ti$ | *I4/mmm (139)* | 533 | 122 | 111.0 | Secondary 1:12 substitution hypothesis; $T_C$ below the 550 K screen. Magnetic reorientation requires assessment [48,51]. |
| $Nd_2Fe_{60}Zr_{0.5}B_6$ | *I4/mmm (139)* | 580 | 121 | 100.0 | Nominal bulk-alloy proposal, not a verified phase; differs from $Nd_2Fe_{14}B$, $P4_2/mnm$ (136) [52]. |
| $Co_2FeGe$ | *Fm-3m (225)* | 1050 | 52 | 12.3 | Known control of reported $T_C$ = 1,073 K [53]. High $T_C$ alone does not identify a hard magnet. |

** Prediction conditions, density, phase fractions and microstructure are unspecified. Space-group symbols only translate the generated numbers.*

$PrFe_{10}Co_2$ offers a high predicted combination (660 K, 135 $A·m^2\ kg^{-1}$, 152.8 $kJ\ m^{-3}$), but Co substitution alone does not establish a stable 1:12 phase or favorable anisotropy. The rare-earth-lean Nd-Fe-Zr-B entry is more appropriately investigated as a multiphase alloy; hard-phase fraction and exchange coupling to Fe-rich regions would control remanence and reversal [6,54]. A further consistency test uses $M_V = \rho M_S$ and the ideal bound $(BH)_{max} \leq B_r^2/(4\mu_0) \leq \mu_0(\rho M_S)^2/4$ [6]. Assuming compatible phase, temperature and mass normalization, the sheet’s $PrCo_5Ga_{0.4}In_{0.6}$ estimate (350 $kJ\ m^{-3}$, 85 $A·m^2\ kg^{-1}$) requires $\rho \geq 12.42\ g\ cm^{-3}$; $Pr_2Co_7H$ (165 $kJ\ m^{-3}$, 66 $A·m^2\ kg^{-1}$) requires $\rho \geq 10.98\ g\ cm^{-3}$. These conditional requirements motivate deferring both high-scoring outputs until density and measurement context are resolved (SI **Table S16**). Even a candidate satisfying this bound needs adequate anisotropy, coercivity and thermal stability; the shortlist therefore defines calculations and phase-resolved measurements, not established magnet performance.

MAG-GPT provides a user-facing route to this workflow through source-attributed retrieval and validated model execution. Retrieval-augmented generation and chemistry-tool agents motivate the separation of reported evidence from computed estimates [23-25]; the companion MAG-GPT manuscript describes its magnetic implementation [55]. In the qualified configuration, the host validates formulas, quantity, unit and backend receipts before presenting MagLM predictions, while database observations retain their source context. Six completed turns produced 11 formula-quantity outputs, including a 600 K estimate for $Fe_2CoB$ and a retrieved 586.1 K database median for $Nd_2Fe_{14}B$. These trials demonstrate attributable access and unit handling; they neither change model weights nor establish material validity or population-level user reliability

## 4. Conclusion and summary

Domain-specific fine-tuning substantially improved open-weight LLMs prediction accuracy for $T_C$, native mass-specific $M_s$ and $(BH)_{max}$ on the unified held-out cohorts. The paired 95% intervals for adding structural context to the specialists crossed zero for all three properties. The multitask model was competitive across the three targets. Compared with the structure-enriched specialists, its $T_C$ MAE was lower with an inconclusive interval, its $M_s$ MAE was nearly identical and its $(BH)_{max}$ MAE was lower by 20.00 $kJ/m^3$ with a paired interval excluding zero. These comparisons describe the fitted models and test cohorts. Measurements on three synthesized $Er_{2-x}Yb_xIn$ compositions show that MagLM reproduces the suppression of Curie temperature with Yb substitution within approximately 7 K, supporting its composition sensitivity within a common primary crystal structure.

Inverse design enables conditional candidate generation with control over formula syntax and requested symmetry. Sparse experimental-reference coverage and shared-corpus forward screening leave target attainment and physical stability unverified. Prospective, phase-confirmed measurements with frozen generation and ranking policies would test these claims. Bootstrap intervals for aggregate error describe the benchmark and candidate-level uncertainty requires separate calibration [47].

## CRediT authorship contribution statement

**AC**: Writing – original draft, Funding Acquisition, Visualization, Investigation, Software, Methodology, Formal analysis, Data curation. **NK**: Data curation, Funding Acquisition. **AK**: Data curation. **YM**: Supervision, Funding Acquisition, Writing – review & editing. **AB**: Data curation, Supervision, Formal analysis, Funding Acquisition, Writing – review & editing. **PS:** Writing – original draft, Writing – review & editing, Formal analysis, Supervision, Funding Acquisition, Project Administration, Conceptualization.

## Declaration of competing interest

The authors declare that they have no known competing financial interests or personal relationships that could have appeared to influence the work reported in this paper.

## Data availability

MagLM will be released in a versioned public repository upon publication with the final accession Code and models (GitHub repository link to be provided).

## Acknowledgements

A.C. acknowledges support by the U.S. Department of Energy, Office of Science, Science Undergraduate Laboratory Internships (SULI) program. The work at Ames National Laboratory was supported by the U.S. Department of Energy, Office of Science, Basic Energy Sciences, Materials Science and Engineering Division. Research was performed at Ames National Laboratory, operated by Iowa State University for the U.S. Department of Energy under contract DE-AC02-07CH11358.